\documentclass[reprint, a4paper, superscriptaddress, amsmath, amssymb, aps, pra, tightenlines, twocolumn]{revtex4} 
\usepackage{color}
\usepackage{graphics}
\usepackage{epsfig}
\usepackage{sansmathaccent}

\begin{document}
	
	\title{Revisiting the Low-Temperature State of the Non-Kramers Triangular Magnet PrMgAl$_{11}$O$_{19}$}
	
	\author{Sheetal Devi}
	\email{smoun254@gmail.com}
	\altaffiliation{Current Address: Graduate School of Engineering, Kyushu Institute of Technology, Kitakyushu 804-8550, Japan\\}
	\affiliation{J\"ulich Centre for Neutron Science (JCNS) at the Heinz Maier-Leibnitz Zentrum (MLZ), Forschungszentrum J\"ulich, Lichtenbergstrasse 1, D-85747 Garching, Germany}
	
	\author{Junda Song}
	\affiliation{J\"ulich Centre for Neutron Science (JCNS) at the Heinz Maier-Leibnitz Zentrum (MLZ), Forschungszentrum J\"ulich, Lichtenbergstrasse 1, D-85747 Garching, Germany}	
	
	\author{Deepak Garg}
	\affiliation{J\"ulich Centre for Neutron Science (JCNS) at the Heinz Maier-Leibnitz Zentrum (MLZ), Forschungszentrum J\"ulich, Lichtenbergstrasse 1, D-85747 Garching, Germany}	
	\affiliation{Department of Neutron and Ion Methods, Nuclear Physics Institute of Czech Academy of Sciences, Řež 292, 25068 Husinec, Czech Republic}
	
	\author{Denis Sheptyakov}
	\affiliation{Laboratory for Neutron Scattering and Imaging, Paul Scherrer Institut, CH-5232 Villigen PSI, Switzerland}
	
	\author{Toni Shiroka}
	\affiliation{Laboratory for Muon Spin Spectroscopy, Paul Scherrer Institute, CH-5232 Villigen PSI, Switzerland}
		
	 \author{Shibabrata Nandi}
	\affiliation{J\"ulich Centre for Neutron Science for Quantum Materials and Collective Phenomena (JCNS-2),
	Forschungszentrum Jülich GmbH, 52425 Jülich, Germany}
	\affiliation{RWTH Aachen, Faculty of Mathematics, Computer Science and Natural Sciences, 52074 Aachen, Germany}
	
	\author{Yixi Su}
	\email{y.su@fz-juelich.de}
	\affiliation{J\"ulich Centre for Neutron Science (JCNS) at the Heinz Maier-Leibnitz Zentrum (MLZ), Forschungszentrum J\"ulich, Lichtenbergstrasse 1, D-85747 Garching, Germany}
			
		\begin{abstract} 
			
	Rare-earth-based hexaaluminates ReMAl$_{11}$O$_{19}$ (Re = rare earth; M = Mg or Zn) provide a platform for investigating quantum magnetism on geometrically frustrated triangular lattices. The low-temperature state of the non-Kramers triangular magnet PrMgAl$_{11}$O$_{19}$ remains under debate, with contrasting interpretations ranging from a quantum spin liquid to an induced quantum-Ising state arising from a splitting of the Pr$^{3+}$ ground-state quasi-doublet. Here, we combine high-resolution neutron diffraction, heat-capacity, muon spin relaxation ($\mu$SR), and inelastic neutron scattering (INS) measurements to investigate its structural and magnetic properties. Neutron diffraction is consistent with a hexagonal average structure described by a single crystallographic Pr($2d$) site and reveals no detectable magnetic Bragg reflections down to 1.8~K. The heat capacity divided by temperature, $C/T$, exhibits a broad maximum near 4.5 K, while the zero-field magnetic heat capacity follows an approximately quadratic temperature dependence below 2 K, without a resolved double-feature anomaly. The $\mu$SR measurements are consistent with persistent fluctuations down to 0.27~K, with no evidence of bulk static electronic order. INS further reveals a broad magnetic feature centered near 1.2~meV, which we interpret as a low-energy CEF excitation of Pr$^{3+}$, with a fitted intrinsic Gaussian FWHM of about 2~meV. Together, these observations are compatible with a locally split non-Kramers manifold in which singlet local ground states coexist with persistent low-temperature magnetic relaxation.
				 
		\end{abstract}			
	
	\maketitle
	
	\section{Introduction} 	
	
	Geometrically frustrated magnets provide a fertile setting for exploring quantum-disordered states, including quantum spin liquids (QSLs), in which magnetic moments remain disordered even at the lowest temperatures because of strong quantum fluctuations \cite{do2017majorana,freedman2010site,janssen2017magnetization}. However, identifying an intrinsic QSL ground state experimentally remains challenging \cite{khatua2023experimental,ramirez2025short,wen2019experimental}, as disorder and competing magnetic interactions can produce similar signatures \cite{zhao2026quenched}. For example, in candidate frustrated magnets such as herbertsmithite and YbMgGaO$_4$, the interpretation of the low-temperature magnetic behaviour is complicated by intrinsic site disorder and possible spin-glass tendencies \cite{freedman2010site,paddison2017continuous,zhu2017disorder}. These challenges motivate the search for frustrated magnets with well-defined magnetic lattices and minimal disorder \cite{li2020spin}.
	
	In this context, rare-earth-based hexaaluminates ReMAl$_{11}$O$_{19}$ (Re = rare earth; M = Mg or Zn) have emerged as promising platforms for investigating quantum magnetism on triangular lattices \cite{ashtar2019reznal,li2024ising}. In these compounds, the magnetic Re$^{3+}$ ions form nearly two-dimensional triangular layers in the $ab$ plane, separated by approximately 11~\AA-thick nonmagnetic Al--O layers along the $c$ axis. Both PrMgAl$_{11}$O$_{19}$ and its Zn analogue, PrZnAl$_{11}$O$_{19}$, host non-Kramers Pr$^{3+}$ ions ($4f^2$, $J=4$), whose low-energy magnetic properties are governed by the local crystal electric field (CEF) and the resulting ground-state quasi-doublet \cite{ma2024possible,bu2022gapless}. The absence of long-range magnetic order and the nearly quadratic temperature dependence of the magnetic heat capacity in PrZnAl$_{11}$O$_{19}$ have been discussed in the context of a gapless QSL \cite{ashtar2019reznal,bu2022gapless}. PrMgAl$_{11}$O$_{19}$ has attracted particular attention following the growth of sizable single crystals, which enabled the investigation of its magnetic anisotropy and crystal structure. These studies reported strong Ising anisotropy, with the easy axis along $c$, and approximately 7$\%$ of the Pr ions displaced from the ideal 2$d$ position towards the 6$h$ site \cite{cao2024synthesis}. The reported Pr-site displacement has raised the possibility of a modified local CEF environment, adding an important structural aspect to the interpretation of its low-temperature magnetic state. Previous structural refinements have also differed in their descriptions of the Al positions, with Cao \textit{et al.} introducing an additional Al(4$e$) position to account for a slight displacement, whereas Li \textit{et al.} retained the high-symmetry Al(2$b$) position \cite{cao2024synthesis,li2024ising}.
	
	The low-temperature state of PrMgAl$_{11}$O$_{19}$, however, remains under debate. Ma \textit{et al.} \cite{ma2024possible} reported the absence of long-range magnetic order and spin freezing down to 50~mK, together with a magnetic heat capacity following approximately a $T^2$ dependence. These observations were interpreted as evidence for a gapless QSL on a triangular lattice. In contrast, Kumar \textit{et al.} \cite{kumar2025induced,kumar2026crystal} proposed that the displacement of Pr ions lifts the degeneracy of the non-Kramers quasi-doublet, producing two singlets and a double-Schottky feature in the heat capacity. They associated the nearly quadratic magnetic heat capacity with induced quantum magnetism, in which the CEF splitting and exchange interactions are comparable, leading to a quantum-disordered Ising state without spinon fractionalization. Other interpretations have also been proposed. Tu \textit{et al.} \cite{tu2024gapped} suggested a gapped $Z_2$ QSL based on the identification of a small spin gap in thermal-conductivity measurements, whereas Li \textit{et al.} \cite{li2024ising} discussed a gapless Ising-type QSL scenario, emphasizing the strong Ising anisotropy and the absence of long-range magnetic order down to 60~mK. Notably, the double-peak feature in the heat capacity reported by Kumar \textit{et al.} \cite{kumar2025induced} has not been reproduced in several other studies \cite{li2024ising,ma2024possible,cao2024synthesis}, or in the related compound PrZnAl$_{11}$O$_{19}$ \cite{bu2022gapless}. These differing interpretations highlight the need to establish the relative roles of local CEF environments, magnetic correlations, and fluctuations in the low-temperature behaviour of PrMgAl$_{11}$O$_{19}$. Importantly, the absence of long-range magnetic order alone cannot distinguish between a QSL and other dynamically disordered states. Measurements sensitive to both the average crystal structure and local magnetic dynamics are therefore essential for constraining the possible ground-state descriptions.
	
	To address the contrasting interpretations, we investigate the low-temperature state of PrMgAl$_{11}$O$_{19}$ using a combination of structural, thermodynamic, and spectroscopic measurements. These techniques allow us to examine the proposed Pr-site off-centering and its possible consequences for the local crystal-field levels, while probing the magnetic response over a range of timescales. Our measurements resolve neither a bulk structural distortion nor long-range magnetic order within their respective sensitivities and temperature ranges. They reveal a broad magnetic excitation and persistent low-temperature muon relaxation, motivating consideration of a locally split non-Kramers manifold alongside residual magnetic interactions and hyperfine effects. By establishing these constraints on both the structural and magnetic properties, our work provides an important basis for assessing the competing descriptions of the low-temperature state of this non-Kramers triangular magnet.
	
	\section{Experimental Details}
	Polycrystalline PrMgAl$_{11}$O$_{19}$ sample was synthesized using a conventional solid-state reaction method. High-purity raw materials, including Pr$_{6}$O$_{11}$ (99.99$\%$), MgO (99.99$\%$), and Al$_{2}$O$_{3}$ (99.99$\%$), were first dried at 900$^{o}$C overnight to prevent moisture contamination. Subsequently, the accurately weighed starting materials were mixed in the stoichiometric ratio and thoroughly ground using an agate mortar and pestle. The resulting mixture was then pressed into pellets and subjected to calcination at 1550$^{o}$C for 5 days, with several intermediate grindings. The phase purity of the obtained sample was confirmed via X-ray powder diffraction (XRD) Bruker D2 phaser utilizing CuK$_{\alpha}$ radiation. DC magnetization measurements were performed as a function of temperature and magnetic field using a Quantum Design Magnetic Property Measurement System (MPMS) in the temperature range of 1.8 to 300 K. The temperature-dependent heat capacity was measured using Physical Properties Measurement System (PPMS) over 200 mK–30 K under magnetic fields up to 30 kOe. A dilution insert was used for measurements below 4 K.
	
	Neutron diffraction and muon spin relaxation measurements were performed at the Paul Scherrer Institute, Villigen, Switzerland. Neutron diffraction (ND) measurements were conducted with the thermal high resolution neutron powder diffractometer (HRPT) at the SINQ target station \cite{fischer2000high}. About 4 g of PrMgAl$_{11}$O$_{19}$ powder was sealed in a cylindrical Vanadium container with $\sim$8 mm diameter. Neutron diffraction data were collected in a 2$\theta$ scattering angles' range of 5$^o$-165$^o$ at three temperatures: 100 K (deep paramagnetic state, pure nuclear structure), and at 20 K and $\sim$1.8 K (above and below the temperature of anomaly in the heat capacity, see below), using different instrument modes. For the nuclear structure refinements, the medium resolution mode and the wavelength $\sim$1.1545 $\text{\AA}$ was used. This allowed for a wide Q-range up to $\sim$10.8 $\text{\AA}^{-1}$ with a huge number of diffraction peaks, and hence - for an extreme quality of the refinements. Additionally, the data collected with $\lambda$$\sim$1.8857 $\text{\AA}$ were collected at 20 K and at $\sim$1.8 K in the high intensity mode of the instrument that allowed to collect a very high intensity of the neutron diffraction data with higher precision at low scattering vector Q values, that revealed no detectable magnetic Bragg reflections down to approximately 1.8~K. The refinements of crystal structure parameters from the x-ray and neutron diffraction data were done using the FullProf Suite \cite{rodriguez1993recent}. Zero-field (ZF) and longitudinal-field (LF) $\mu$SR measurements were performed on the Versatile Muon Spectrometer (VMS) down to 0.27 K using a nearly 100$\%$ polarized muon beam. A dilution refrigerator was used to achieve the lowest temperature of 0.27 K. These measurements were conducted on a powder sample of about 0.4 g pressed into a pellet of 10 mm diameter with a thickness of about 1.5 mm, mounted on a copper plate using diluted GE Varnish, and covered with silver foil. The $\mu$SR data were analyzed using the musrfit software \cite{suter2012musrfit}.
	
	Inelastic neutron scattering (INS) experiments were carried out on the cold-neutron diffuse scattering time-of-flight spectrometer DNS~\cite{su2015dns} at the Heinz Maier-Leibnitz Zentrum (MLZ), Garching, Germany, during a commissioning phase of the instrument. A powder sample of PrMgAl$_{11}$O$_{19}$ at about 2~g was mounted in an annular cylinder sample holder made with oxygen-free copper and sealed in He atmosphere and cooled in a top-loading CCR cryostat. An incident wavelength of $\lambda = 4.74$~$\AA$ ($E_i = 3.64$~meV) was used with a chopper frequency of 100~Hz. Measurements without polarization analysis were performed at $T = 3.5$ and 35~K with the polarizer removed, at five detector-bank positions. Polarized measurements were performed at 3.5~K using $XYZ$ polarization analysis~\cite{scharpf1993xyz,schweika2010xyz}: the spin-flip (SF) cross sections were measured with the neutron polarization along $x$, $y$, and $z$, and the non-spin-flip (NSF) cross section along $x$, at two detector-bank positions. The definition of $x$, $y$, and $z$ follows the standard notation used in polarized neutron scattering technique, except that $x$ is parallel to the average $Q$ direction. The flipping-ratio for all three guide-field directions in the INS mode is about 15. Vanadium measurements in both configurations were used for detector-efficiency normalization and to determine the elastic energy resolution, 0.81~meV (polarized) and 0.65~meV (unpolarized) full width at half maximum (FWHM). The data were reduced with \textsc{Mantid}~\cite{arnold2014mantid}. Energy cuts were integrated over $|Q| = 0.6$--1.8~\AA$^{-1}$ with 0.1~meV bins and fitted between 0.8 and 2.3~meV with a Gaussian convoluted with the measured vanadium line shape; the widths quoted are the intrinsic (resolution-deconvoluted) Gaussian FWHM.
	
	\section{Experimental Results}
	
	Our room-temperature XRD pattern is consistent with a hexagonal ($P6_3/mmc$) structure, confirming the single-phase nature of the sample and the absence of detectable impurity reflections. The refined lattice parameters, ($a=b=5.5921(1)$)~$\AA$ and ($c=21.9035(2)$)~$\AA$, agree well with previous reports \cite{ma2024possible,cao2024synthesis}. Rietveld refinements using both single- and two-Pr-site models yielded satisfactory fits, with only marginal differences in the refinement quality. Thus, the XRD data alone do not provide conclusive evidence for the presence of a second crystallographic Pr site. Furthermore, owing to the limited sensitivity of XRD to the lighter elements (Al, Mg, and O) in the presence of heavy Pr, the detailed cation distribution and subtle positional deviations cannot be reliably determined from XRD alone. Therefore, neutron diffraction measurements were performed to obtain complementary structural information, taking advantage of the different neutron scattering lengths of the constituent elements.

	\begin{figure}[t]
	\begin{center}
	\includegraphics[scale=0.65]{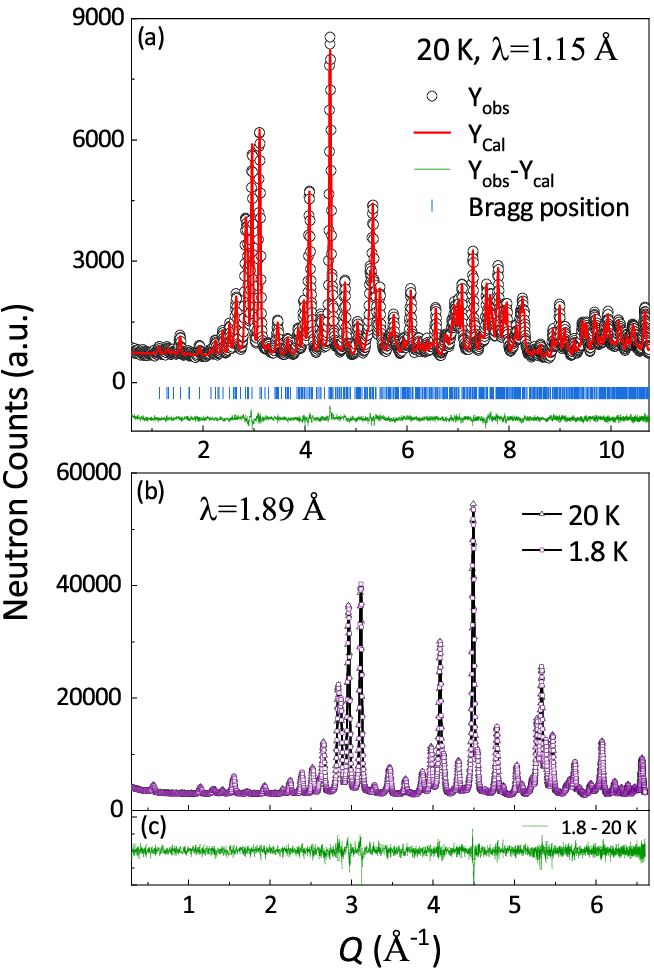}
	\caption{(a) Rietveld-refined ND pattern of PrMgAl$_{11}$O$_{19}$ at 20 K. (b) ND patterns at 1.8 and 20 K. (c) Difference between the 1.8 and 20 K patterns, showing no detectable magnetic contribution.}
	\end{center}
	\vspace{-15pt}
	\end{figure} 
	
	Medium-resolution and high-intensity ND data collected at 20 K with wavelengths of approximately 1.15~$\AA$ and 1.8857~$\AA$, respectively, were refined simultaneously using both single- and two-Pr-site models. A satisfactory refinement was obtained using a single Pr(2$d$)-site model (Fig.~1(a)). Introducing a second Pr(6$h$) site did not lead to any discernible improvement in the Rietveld refinement, providing no evidence for the previously proposed Pr-site off-centering \cite{cao2024synthesis,kumar2025induced}, at least within the sensitivity of the present measurements. Although a subsequent refinement yielded a small occupancy at the additional Pr site, this model introduces an additional structural position at an unrealistically short distance of 1.59~$\AA$ from a neighbouring Al site. Moreover, the inclusion of additional structural parameters without a significant improvement in the refinement does not provide sufficient evidence to establish the proposed site. We therefore retain the single-Pr-site model. The Rietveld analysis of the medium-resolution ND data (1.15~$\AA$) is shown in Fig.~1(a), and the refined structural parameters are listed in Table~I. The refinement further indicates approximately 50$\%$ occupancy of Al and Mg at the 4$f$ site $(1/3, 2/3, 0.02753)$. No Al/Mg disorder was detected at the 12$k$ and the second 4$f$ site. These results are consistent with previous reports on PrMgAl$_{11}$O$_{19}$ \cite{li2024ising} and neutron diffraction results reported for its sister compound CeMgAl$_{11}$O$_{19}$ \cite{gao2026spin}.
	
  	To investigate possible magnetic contributions, ND data were collected at 1.8 and 20~K using a wavelength of 1.8857~$\AA$ as shown in Fig.~1(b). The diffraction patterns exhibit excellent overlap, and no additional reflections are observed in the 1.8--20~K difference curve (Fig.~1(c)). This indicates the absence of magnetic Bragg peaks and hence the lack of long-range magnetic order down to 1.8~K, consistent with earlier macroscopic studies \cite{ma2024possible}. Overall, the XRD and ND results are consistent with a hexagonal $P6_3/mmc$ average structure described by a single crystallographic Pr site, with partial Al/Mg mixing at the $4f$ site. No evidence of Pr-site off-centering or long-range magnetic order down to 1.8~K is found within the sensitivity of the present measurements.

\begin{table*}[t]
	\centering
	\caption{Fractional atomic coordinates, Wyckoff position (WP) and site occupancies obtained from the Rietveld refinement of the neutron diffraction data for PrMgAl$_{11}$O$_{19}$ at 20~K, using the hexagonal $P6_3/mmc$ structural model with a single crystallographic Pr(2$d$) site. The refinement reliability factors are $R_p=5.67\%$, $R_{wp}=6.51\%$, and $R_B=2.13\%$.}
	 \setlength{\tabcolsep}{14pt}
	\begin{tabular}{c c c c c c}
		\hline
		Atom & WP & $x$ & $y$ & $z$ & Occupancy \\
		\hline
		Pr    & 2$d$  & $1/3$       & $2/3$       & $3/4$          & 1 \\
		Al    & 2$a$  & 0           & 0           & 0              & 1 \\
		Al    & 2$b$  & 0           & 0           & $1/4$          & 1 \\
		Al/Mg & 4$f$  & $1/3$       & $2/3$       & 0.02753(12)    & 0.51(1)/0.49(1) \\
		Al    & 4$f$  & $1/3$       & $2/3$       & 0.18953(11)       & 1 \\
		Al    & 12$k$ & 0.16736(42) & 0.33472(85) & 0.60815(5)     & 1 \\
		O     & 4$e$  & 0           & 0           & 0.15170(10)    & 1 \\
		O     & 4$f$  & $1/3$       & $2/3$       & 0.55823(11)    & 1 \\
		O     & 6$h$  & 0.18097(38) & 0.36191(76) & $1/4$          & 1 \\
		O     & 12$k$ & 0.15173(23) & 0.30360(46) & 0.05417(5)     & 1 \\
		O     & 12$k$ & 0.50583(25) & 0.01167(51) & 0.15242(4)     & 1 \\
		\hline
	\end{tabular}
\end{table*}
	
		\begin{figure}[t]
		\begin{center}
			\includegraphics[scale=0.5]{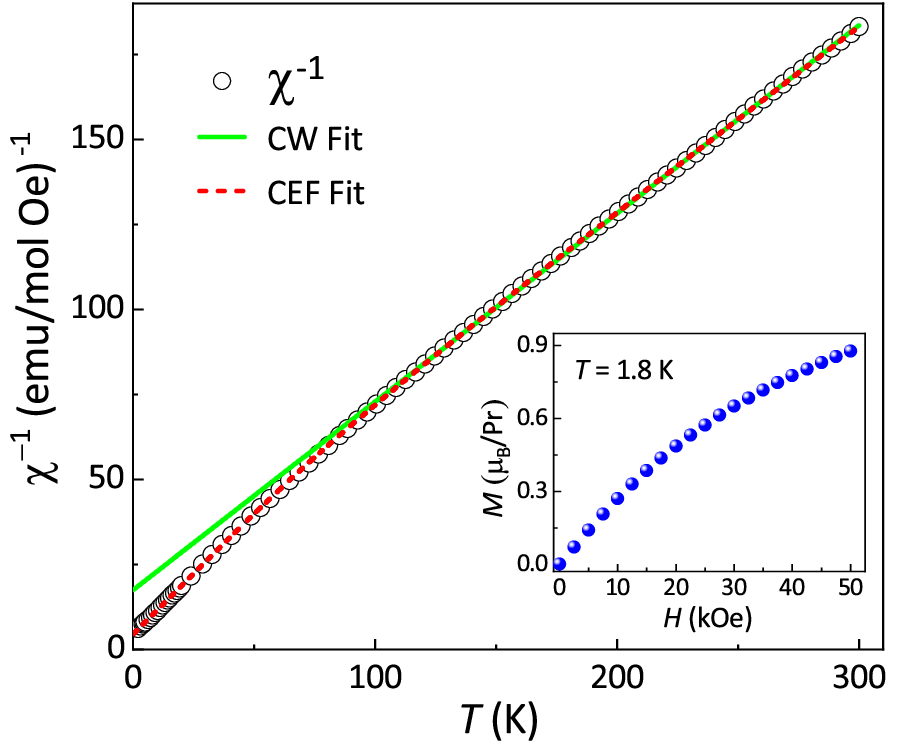}
			\caption{Temperature dependence of inverse magnetic susceptibility measured at 1 kOe. The solid and dotted lines are the fits to CW law and two level CEF model respectively. The inset shows the field dependence of isothermal magnetization at 1.8 K.}
		\end{center}
		\vspace{-15pt}
	\end{figure} 
	
	Figure 2 presents the temperature dependence of the inverse magnetic susceptibility, $\chi^{-1}(T)$. Consistent with previous studies \cite{ma2024possible,cao2024synthesis} and our ND results, no anomaly associated with magnetic ordering is observed down to 1.8 K. Despite the presence of nonmagnetic-site disorder, no splitting is observed between the zero-field-cooled (ZFC) and field-cooled (FC) curves, providing no indication of disorder-induced spin freezing. Similar temperature-dependent behavior has been reported for the related compound PrZnAl$_{11}$O$_{19}$ \cite{bu2022gapless}, where the magnetic susceptibility and AC susceptibility remain featureless down to 50 mK, indicating the absence of a spin-glass transition.
	
	At temperatures above 100 K, the susceptibility follows the Curie--Weiss (CW) law, $\chi=C/(T-\theta_{\rm CW})$, yielding an effective magnetic moment of 4.42 $\mu_{\rm B}$/Pr and a negative Curie--Weiss temperature, $\theta_{\rm CW}\approx-31.5(3)$ K. For comparison, a high-temperature CW fit above 200 K for the isostructural compound PrZnAl$_{11}$O$_{19}$ yielded an effective moment of 3.57 $\mu_{\rm B}$/Pr and $\theta_{\rm CW}=-44$ K \cite{bu2022gapless}. In this temperature range, crystal electric field (CEF) excitations contribute significantly, consistent with analogous energy levels at $\sim$12 and 35 meV reported for PrZnAl$_{11}$O$_{19}$ \cite{bu2022gapless}. 
	A Curie--Weiss fit restricted to $T<50$~K gives $\theta_{\rm CW}\approx-7$ K. These low-temperature fit parameters are phenomenological and may contain contributions from both exchange and the low-energy CEF term. This value is in good agreement with previous reports for PrMgAl$_{11}$O$_{19}$, which obtained $\theta_{\rm CW}=-6.4$ K from powder measurements and approximately $-8$ K from single-crystal measurements \cite{ma2024possible,cao2024synthesis}. The corresponding low-temperature effective moment is $\mu_{\rm eff}=3.38~\mu_{\rm B}$/Pr, comparable to the value of approximately 2.96 $\mu_{\rm B}$/Pr reported in the earlier powder study of PrMgAl$_{11}$O$_{19}$ \cite{ma2024possible}. Furthermore, the temperature dependence of $\chi(T)$ is well described by a two-level CEF model (as shown in Fig.~2), consistent with the ground-state doublet picture \cite{cao2024synthesis} and the Curie--Weiss analysis. The isothermal magnetization (inset of Fig.~2) remains unsaturated up to 50 kOe, reaching 0.9~$\mu_{\rm B}$/Pr. This unsaturated behavior is consistent with the strong Ising-type magnetic anisotropy reported in single-crystal studies, which identify the $c$ axis as the easy axis \cite{cao2024synthesis,ma2024possible}.
	
		\begin{figure}[t]
		\begin{center}
			\includegraphics[scale=0.5]{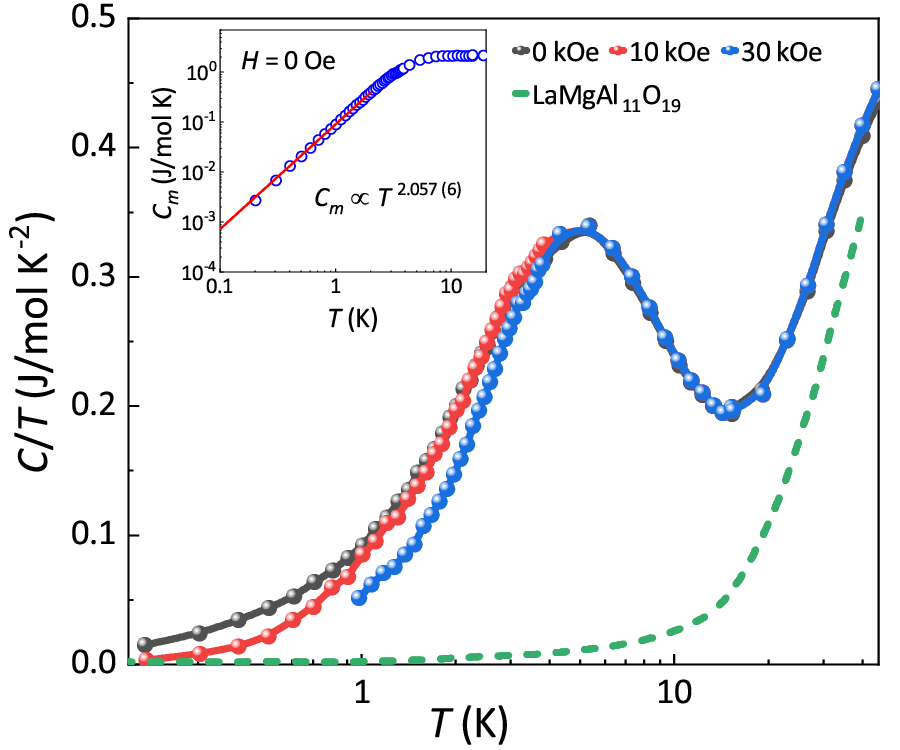}
			\caption{Field-dependent $C/T$ of PrMgAl$_{11}$O$_{19}$ showing a broad Schottky-like anomaly with little field dependence up to 30~kOe. The	inset shows the $C_m\propto T^\alpha$ fit to the zero-field data below 2~K. The data on non-magnetic LaMgAl$_{11}$O$_{19}$ is taken from Ref. \cite{ma2024possible}}
		\end{center}
		\vspace{-15pt}
	\end{figure}
	
	Figure 3 displays the heat capacity divided by temperature, $C/T$, of PrMgAl$_{11}$O$_{19}$ measured at $H=0$, 10, and 30 kOe down to 0.2 K. Despite the finite magnitude of the low-temperature Curie--Weiss temperature ($|\theta_{\rm CW}|\approx 7$ K), no $\lambda$-like anomaly indicative of long-range magnetic ordering is observed down to the lowest measured temperature. Instead, a broad maximum in $C/T$ is detected near $T\approx 4.5$ K, consistent with previous reports on single crystals of PrMgAl$_{11}$O$_{19}$ \cite{cao2024synthesis,ma2024possible} and the sister compound PrZnAl$_{11}$O$_{19}$ \cite{bu2022gapless}. An independent heat-capacity study of PrMgAl$_{11}$O$_{19}$ also reported a gentle anomaly, with a maximum around 8 K \cite{gagarin2024heat}. In contrast, Kumar et al. \cite{kumar2025induced} reported a double-feature anomaly in their single-crystal measurements, which is not observed in our data. The broad heat-capacity feature near 4.5~K remains nearly unchanged up to 30~kOe. Nevertheless, the absence of a resolved second feature does not exclude a low-energy CEF contribution or a distribution of local splittings. Notably, a similar double-feature anomaly has also not been reported in other studies of PrMgAl$_{11}$O$_{19}$ \cite{cao2024synthesis,ma2024possible,gagarin2024heat} or in the related compound PrZnAl$_{11}$O$_{19}$ \cite{bu2022gapless}. At higher fields, previous studies have reported a gradual shift of the peak towards higher temperatures, reminiscent of Schottky-like behavior \cite{cao2024synthesis,ma2024possible}.
	
	To isolate the magnetic contribution, the heat capacity of the nonmagnetic analog LaMgAl$_{11}$O$_{19}$, taken from Ref. \cite{ma2024possible}, was subtracted from the total heat capacity $C$, yielding the magnetic contribution $C_m$. Below 2 K, the resulting $C_m(T)$ follows a nearly perfect power-law behavior. A fit to $C_m=AT^\alpha$ for the zero-field data yields $\alpha=2.057(6)$, in close agreement with the values reported for PrMgAl$_{11}$O$_{19}$ ($\alpha=1.98(2)$) \cite{ma2024possible} and PrZnAl$_{11}$O$_{19}$ ($\alpha=1.897(7)$) \cite{bu2022gapless}. Such a nearly quadratic temperature dependence is compatible with low-energy excitations in certain quantum-disordered states, including some QSL scenarios. This possibility is consistent with inelastic neutron scattering measurements on single crystals, which reveal a broad continuum of excitations extending up to $\sim$2.5 meV at 55 mK \cite{ma2024possible}. However, the nature of the low-energy excitations in PrMgAl$_{11}$O$_{19}$ remains under debate. Kumar et al. \cite{kumar2025induced} attributed the observed low-energy excitations to induced quantum magnetism arising from a splitting of the non-Kramers doublet into two singlets by an intrinsic transverse field. Their interpretation is supported by the double-Schottky anomaly observed in their heat-capacity measurements. In our data, the additional heat-capacity feature is not resolved, and the diffraction refinement does not require a second crystallographic Pr site. These observations do not exclude locally varying CEF splittings. For two singlets separated by $\Delta$, the Schottky maximum in $C/T$ occurs at $T_{\max}\simeq\Delta/(3.244 k_{\mathrm B})$; thus, $\Delta=1.2$~meV gives $T_{\max}\approx 4.3$ K, close to the observed broad maximum. This agreement supports the compatibility of the thermodynamic and INS energy scales with a split-singlet picture, without establishing a unique level scheme. The nearly quadratic zero-field magnetic heat capacity requires additional low-energy spectral weight, whose microscopic origin remains unresolved.

	\begin{figure}[t]
		\begin{center}
			\includegraphics[scale=0.45]{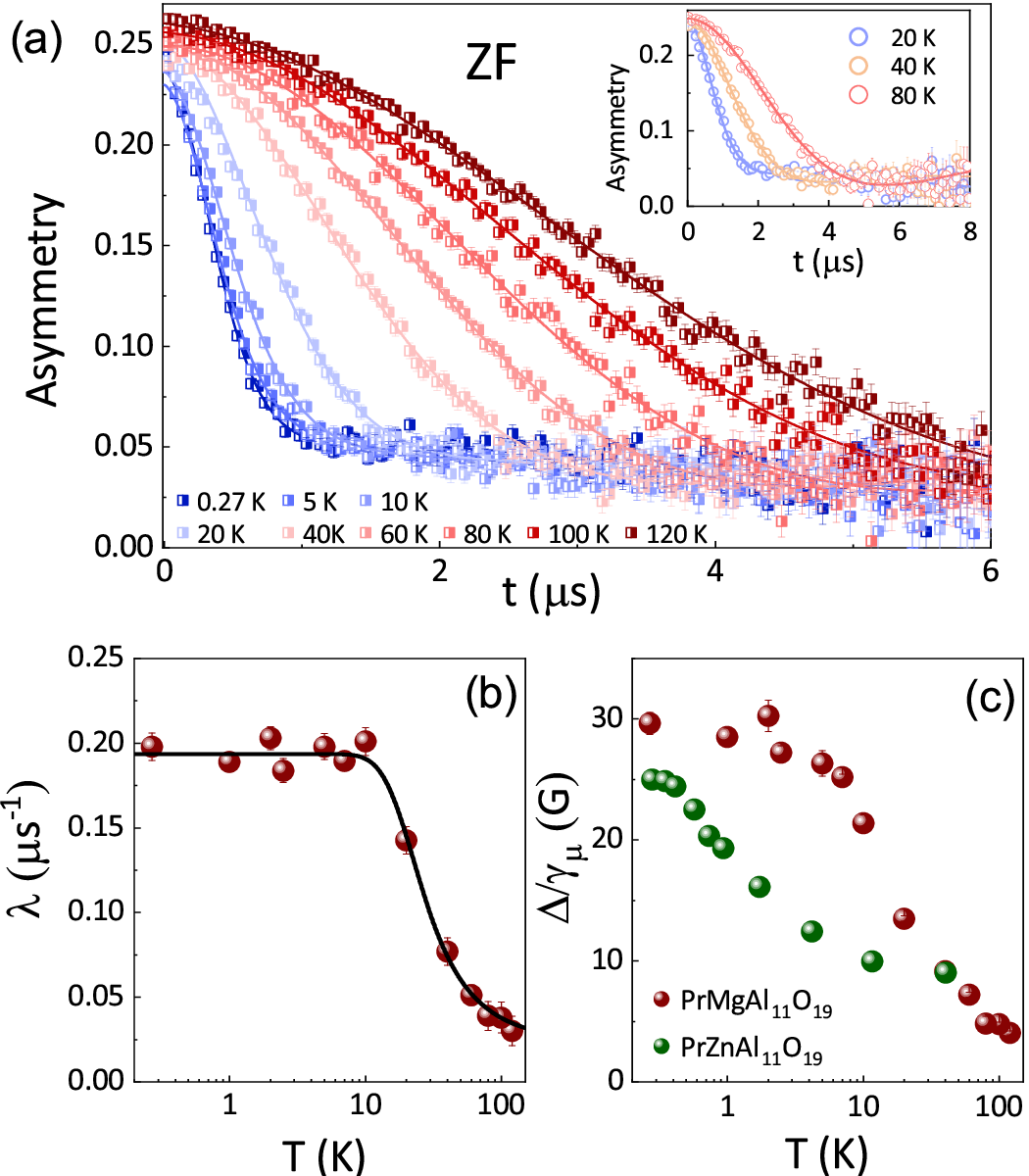}
			\caption{(a) ZF-$\mu$SR spectra measured at various temperatures between 0.27 and 120 K. The solid lines are the fits as explained in the main text. Inset shows the ZF spectra at selected high-temperatures showing Kubo-Toyabe behavior. (b) Temperature dependence of the relaxation rate $\lambda$, where solid line is a guide to the eye. (c) $\Delta/\gamma_{\mu}$ denotes the local-field distribution width at the muon site. For comparison, $\Delta/\gamma_{\mu}$ values for PrZnAl$_{11}$O$_{19}$ are plotted using data from Ref.\cite{bu2022gapless}.}
		\end{center}
		\vspace{-15pt}
	\end{figure} 
	
	To gain microscopic insight into the low-temperature magnetic dynamics of PrMgAl$_{11}$O$_{19}$, ZF- and LF-$\mu$SR measurements were carried out down to 0.27 K. Representative ZF spectra at various temperatures are shown in Fig. 4(a). At high temperatures, the asymmetry follows a Gaussian Kubo-Toyabe (KT) form, characteristic of relaxation due to randomly oriented quasi-static nuclear fields with a Gaussian distribution. The spectra are well described by $A(t)=A_0KT^{\mathrm{G}}(t)e^{-\lambda t}$, where $KT^{\mathrm{G}}(t)=\frac{1}{3}+\frac{2}{3}(1-\Delta^2t^2)e^{-\Delta^2t^2/2}$, $\Delta$ represents the width of the static field distribution, and $\lambda$ is the dynamic relaxation rate associated with fluctuating electronic moments \cite{turner1985skewed}. The extracted parameters, $\Delta/\gamma_\mu=4.5$ G and $\lambda=0.024(6)$ $\mu$s$^{-1}$ at 120 K, are comparable to those in PrZnAl$_{11}$O$_{19}$ \cite{bu2022gapless}, indicating that the relaxation at high temperatures is dominated by nuclear moments. As the temperature decreases, the characteristic KT minimum becomes shallower and gradually disappears below $\sim$10 K, reflecting enhanced low-frequency fluctuations. The spectra over the entire temperature range are well reproduced by a Gaussian-broadened Gaussian (GbG) model multiplied by an exponential term, $A(t)=A_0G_{\mathrm{GbG}}(t)e^{-\lambda t}$, which accounts for a small electronic contribution atop the dominant nuclear relaxation. The temperature dependence of $\lambda(T)$ displayed in Fig. 4(b) shows a gradual increase on cooling followed by a saturation below $\sim$10 K, consistent with persistent spin dynamics down to the lowest measured temperature. Figure 4(c) further presents the temperature evolution of the local field width $\Delta/\gamma_\mu$, which increases from $\sim$4.5 G at 120 K to about 30 G at 0.27 K, comparable to the behavior observed in PrZnAl$_{11}$O$_{19}$ \cite{bu2022gapless}. This smooth increase without any anomaly provides no evidence for a magnetic transition or the development of a sizable static electronic field. Importantly, no oscillations or recovery of the ``1/3'' tail are observed, indicating the absence of detectable long-range magnetic order or static spin freezing down to the lowest measured temperature within the experimental sensitivity.
	
	\begin{figure}[t]
		\begin{center}
			\includegraphics[scale=0.45]{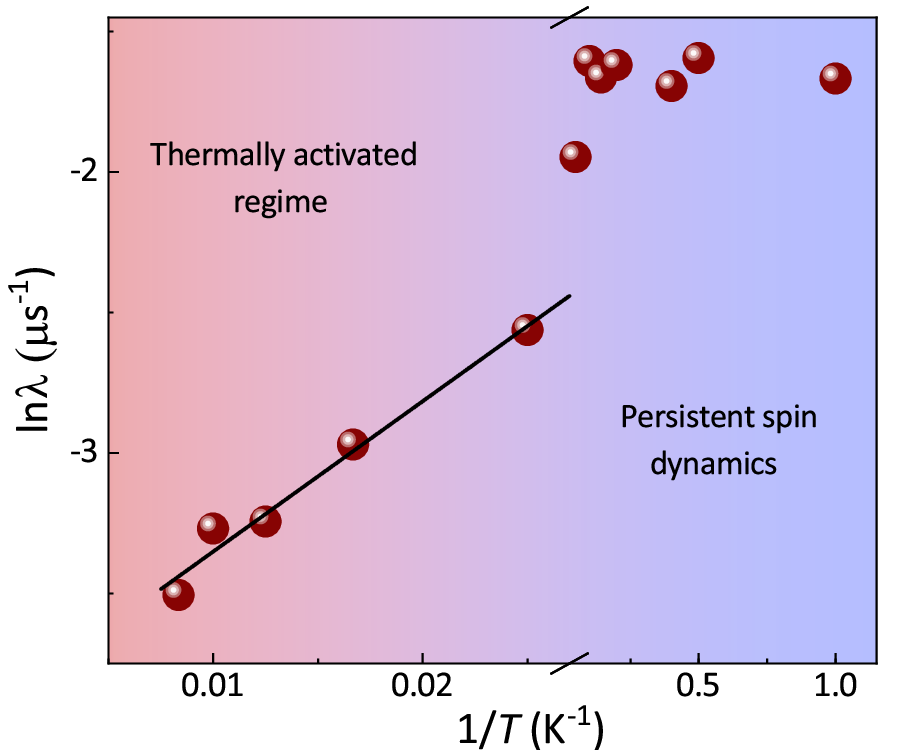}
			\caption{Arrhenius plot of the relaxation rate $\lambda(T)$ for $T \ge 40$ K. The linear region corresponds to the thermally activated regime, while the saturation of $\lambda(T)$ below $\sim$10 K indicates a crossover to a persistent spin-dynamics regime.}
		\end{center}
		\vspace{-15pt}
	\end{figure} 
	
	This overall temperature evolution parallels that observed in other triangular-lattice quantum spin-liquid candidates, such as NaYbO$_2$ \cite{ding2019gapless}, TbBO$_3$ and Yb(BaBO$_3$)$_3$ \cite{khatua2026spin}, where a temperature-independent relaxation plateau is often interpreted as evidence of persistent low-energy spin fluctuations and, in some candidate QSLs, has been associated with gapless excitations. In the same family, NdZnAl$_{11}$O$_{19}$ also exhibits a temperature-independent muon spin relaxation plateau below $\sim$15 K, indicating slow but persistent spin dynamics down to the millikelvin regime \cite{cao2025magnetic}. For PrMgAl$_{11}$O$_{19}$, the temperature dependence of the muon spin relaxation rate $\lambda(T)$ (Fig.~5) follows an Arrhenius-type behavior, $\lambda\propto\exp(-E_a/k_BT)$, above 40 K, with an activation energy $E_a/k_B=54(5)$ K, indicating thermally activated spin fluctuations in this temperature regime. Between 10 and 40 K, $\lambda(T)$ deviates from the Arrhenius behavior and approaches a nearly temperature-independent plateau below $\sim$10 K, indicating a crossover to persistent low-energy spin dynamics.
	
	Figure 6 shows the LF--$\mu$SR spectra collected at 0.27 and 40 K. Application of a LF progressively decouples the muon polarization. At 40 K, a field of approximately 50 G is sufficient to largely recover the initial asymmetry, whereas a somewhat larger field ($\sim$400 G) is required at 0.27 K. The larger decoupling field at base temperature is consistent with an increased quasi-static local-field contribution and/or slower fluctuations at low temperatures. Nevertheless, the local fields remain relatively weak and can be effectively decoupled by modest LF. These results indicate that the quasi-static contribution is small and do not suggest the development of bulk long-range magnetic order.
	
	\begin{figure}[t]
	\begin{center}
	\includegraphics[scale=0.65]{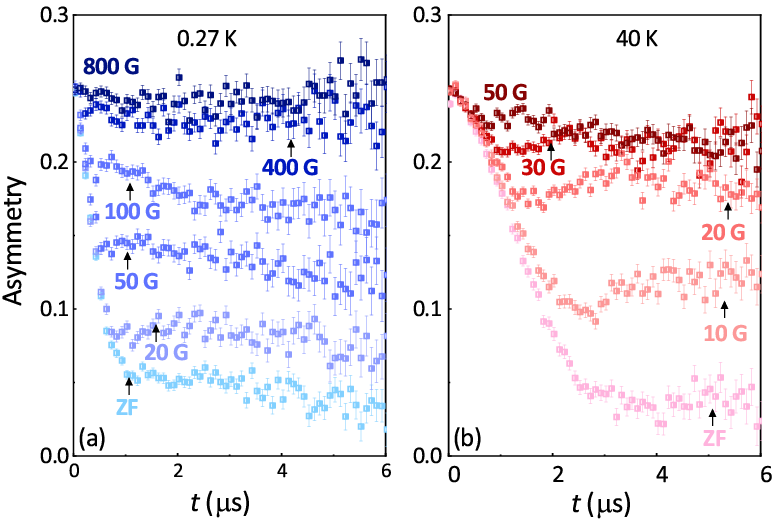}
	\caption{LF-$\mu$SR spectra of PrMgAl$_{11}$O$_{19}$ at (a) 0.27 K and (b) 40 K, showing progressive decoupling with increasing LF.}
	\end{center}\vspace{-15pt}
	\end{figure}
	
		\begin{figure*}[t]
		\includegraphics[scale=0.95]{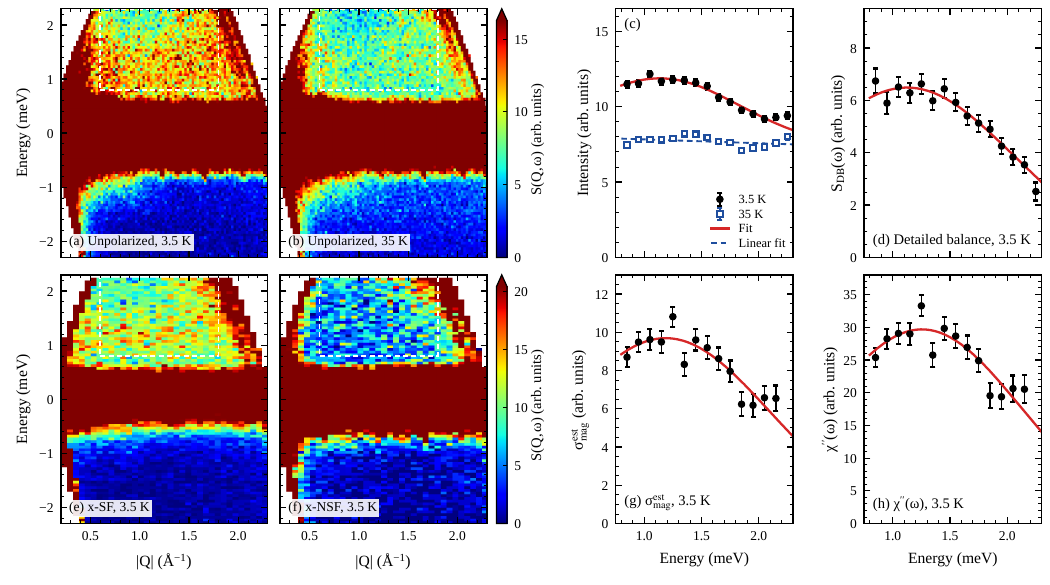}
		\caption{INS spectra of PrMgAl$_{11}$O$_{19}$ powders measured on DNS with $\lambda = 4.74$~\AA. (a), (b) $S(Q,\omega)$ without polarization analysis at $T = 3.5$ and 35~K. (c) Energy cuts integrated over $|Q| = 0.6$--1.8~\AA$^{-1}$ (see the dashed boxes in (a), (b), (e), (f)) at 3.5~K (filled circles) and 35~K (open squares); the dashed line is a linear fit to the 35~K data, used as the background for the fit (solid line) of a resolution-convoluted Gaussian to the 3.5~K data. (d) 3.5~K spectrum $S_{\mathrm{DB}}$ reconstructed by detailed balance (see Eq.~(\ref{eq:db})) from the difference of the 3.5 and 35~K cuts. (e), (f) Polarized $S(Q,\omega)$ at 3.5~K in the $x$-SF and $x$-NSF channels. (g) The estimated total magnetic cross section $\sigma_{\mathrm{mag}}^{\mathrm{est}} = (\mathrm{SF}_x + \mathrm{SF}_y + \mathrm{SF}_z)/2 - \mathrm{NSF}_x$ at 3.5~K for the same cut and (h) the corresponding dynamical susceptibility $\chi^{\prime\prime}$. Solid lines in (d), (g), and (h) are fits of a resolution-convoluted Gaussian without background (see Table~\ref{tab:fits}). Error bars represent one standard deviation.}
		\label{fig:ins}
	\end{figure*}	
	
	The weak, readily decoupled quasi-static fields may originate from hyperfine-enhanced Pr nuclear moments. A low-lying CEF manifold can provide a finite Van Vleck susceptibility and thereby enhance the nuclear magnetic response even when the local electronic ground state is a singlet. Such a mechanism has been discussed for the singlet-based quantum paramagnet Pr$_3$BWO$_9$~\cite{Nagl2024Pr3BWO9}. Muon-induced changes to the local CEF may further modify this response, as discussed in other non-Kramers $\text{Pr}^{3+}$-based systems, such as $\text{Pr}_2\text{Ir}_2\text{O}_7$ \cite{maclaughlin2009weak}, $\text{Pr}_2B_2\text{O}_7$ ($B = \text{Sn, Zr, Hf}$) \cite{foronda2015anisotropic}, and PrZnAl$_{11}$O$_{19}$ \cite{bu2022gapless}. The finite low-temperature exponential relaxation is consistent with persistent fluctuations, but the present analysis does not uniquely separate electronic and hyperfine-enhanced nuclear contributions. The $\mu$SR results therefore provide no evidence for bulk static electronic order and do not exclude singlet local CEF ground states.
	
	Without polarization analysis, a broad inelastic signal is observed between about 0.8 and 2.3~meV at 3.5~K (Figs.~\ref{fig:ins}(a) and \ref{fig:ins}(c)). At 35~K this intensity becomes much weaker and nearly featureless, but does not vanish (Figs.~\ref{fig:ins}(b) and \ref{fig:ins}(c)). Using a linear fit to the 35~K cut as background, the 3.5~K cut is described by a Gaussian centered at $E_0 = 1.17(4)$~meV with FWHM $= 1.4(1)$~meV (Fig.~\ref{fig:ins}(c)). Because the 35~K spectrum still contains magnetic scattering, this procedure may modify the line shape and fitted width. The energy-gain side of the 3.5~K\,$-$\,35~K difference is negative, as expected from detailed balance for an excitation out of a thermally depopulated ground state, whereas phonon scattering would increase with temperature on both sides. We therefore used detailed balance, $S(-E) = \exp(-E/k_BT)\,S(E)$, to reconstruct the 3.5~K spectrum from the difference $D(E) = I(T_1) - I(T_2)$,
	
	\begin{equation}
		S_{\mathrm{DB}}(E) =
		\frac{D(E) - \exp(E/k_BT_2)\,D(-E)}
		{1 - \exp(-E/k_BT_1 + E/k_BT_2)},
		\label{eq:db}
	\end{equation}
	
	\noindent with $T_1 = 3.5$~K and $T_2 = 35$~K. For spectra obeying detailed balance, this removes temperature-independent background and reconstructs the sample response at 3.5~K. With phonon scattering negligible in the accessed small-$Q$ range, we use it to estimate the magnetic response. $S_{\mathrm{DB}}$ yields $E_0 = 1.13(9)$~meV and FWHM $= 2.1(3)$~meV (Fig.~\ref{fig:ins}(d)).
	
		\begin{table}[htbp]
		\caption{Center $E_0$ and intrinsic (resolution-deconvoluted) FWHM of the broad excitation at 3.5~K, from fits of a Gaussian convoluted with the measured instrumental line shape between 0.8 and 2.3~meV. The instrumental FWHM at the elastic line is 0.65~meV without and 0.81~meV with polarization analysis. Numbers in parentheses give one standard deviation in the last digit.}
		\label{tab:fits}
		\begin{ruledtabular}
			\begin{tabular}{llcc}
				Panel & Spectrum & $E_0$ (meV) & FWHM (meV) \\
				\hline
				Fig.~\ref{fig:ins}(c) & Unpolarized, 3.5~K\footnote{On a linear background from a fit to the 35~K data; all other fits have no background.} & 1.17(4) & 1.4(1) \\
				Fig.~\ref{fig:ins}(d) & Unpolarized, $S_{\mathrm{DB}}$ & 1.13(9) & 2.1(3) \\
				Fig.~\ref{fig:ins}(g) & Polarized, $\sigma_{\mathrm{mag}}^{\mathrm{est}}$ & 1.18(7) & 2.0(3) \\
				Fig.~\ref{fig:ins}(h) & Polarized, $\chi^{\prime\prime}$ & 1.25(5) & 1.9(2) \\
			\end{tabular}
		\end{ruledtabular}
	\end{table}
	
	The polarized data establish the magnetic origin of the signal: the inelastic intensity is considerably stronger in the SF than in the NSF channel (Figs.~\ref{fig:ins}(e) and \ref{fig:ins}(f)). Assuming negligible spin-incoherent scattering and phonon contribution in the fitted energy range, and a Sch\"arpf angle close to zero, we use $\sigma_{\mathrm{mag}}^{\mathrm{est}} = (\mathrm{SF}_x + \mathrm{SF}_y + \mathrm{SF}_z)/2 - \mathrm{NSF}_x$ as an approximate estimation of the total magnetic scattering. It vanishes within errors on the neutron-energy-gain side, where magnetic intensity is strongly suppressed by detailed balance, and is strongly positive above the elastic line. A Gaussian fit without background gives $E_0 = 1.18(7)$~meV and FWHM $= 2.0(3)$~meV (Fig.~\ref{fig:ins}(g)). The dynamical susceptibility obtained from $\sigma_{\mathrm{mag}}^{\mathrm{est}}$ via the fluctuation--dissipation theorem, $\chi^{\prime\prime} = \pi[1 - \exp(-\hbar\omega/k_BT)]\,S(Q,\omega)$, gives consistent values, $E_0 = 1.25(5)$~meV and FWHM $= 1.9(2)$~meV (Fig.~\ref{fig:ins}(h)). The fit results are summarized in Table~\ref{tab:fits}. The analysis of the polarized and unpolarized INS data consistently indicates a broad magnetic excitation feature centered near 1.2~meV, with a fitted intrinsic Gaussian FWHM of approximately 2~meV in the spectra. We interpret this feature as a low-energy CEF excitation of Pr$^{3+}$, compatible with transitions within a locally split ground-state quasi-doublet. Its substantial width may arise from a distribution of local CEF transition energies, a finite excitation lifetime, or a combination of these effects. The present INS data do not distinguish these possibilities.

	\section{Discussion and Outlook}
	
	Our combined structural, thermodynamic, magnetic, and spectroscopic measurements provide a comprehensive picture of the low-temperature state of PrMgAl$_{11}$O$_{19}$ and help address the contrasting interpretations reported for this compound. The absence of long-range magnetic order and the nearly quadratic low-temperature magnetic heat capacity have been discussed as evidence for a gapless quantum spin liquid (QSL) \cite{ma2024possible}, while an induced quantum-Ising scenario arising from a splitting of the non-Kramers doublet has also been proposed \cite{kumar2025induced}. Other studies have considered alternative QSL descriptions, including an Ising-type state \cite{li2024ising} and a gapped $Z_2$ state \cite{tu2024gapped}. Our results reveal persistent low-temperature muon relaxation and no detectable bulk static electronic order, while the broad INS feature motivates a description involving locally split CEF states.
	
	The structural results are particularly relevant to the proposed distortion-induced splitting. Our neutron diffraction refinement is well described by the hexagonal magnetoplumbite-type structure with a single crystallographic Pr(2$d$) site. Although a small occupancy was obtained at the additional Pr(6$h$) site in a trial refinement, its inclusion did not produce a discernible improvement in the fit and resulted in an unrealistically short distance of 1.59~$\AA$ to a neighbouring Al site. We therefore find no conclusive evidence for the proposed Pr-site off-centering within the sensitivity of our measurements. The refinement instead reveals partial Al/Mg disorder at the 4$f$ site. Furthermore, no temperature-dependent structural change or symmetry lowering is resolved between 20 and 1.8~K. These results do not support a coherent crystallographic distortion as the origin of the proposed splitting of the Pr ground-state quasi-doublet \cite{kumar2025induced,kumar2026crystal}. However, they do not exclude local modifications of the crystal-field environment associated with structural disorder.
	
	The thermodynamic and magnetic measurements reveal no long-range magnetic order or spin freezing down to the lowest measured temperatures, despite the antiferromagnetic interactions indicated by the Curie--Weiss analysis. The broad heat-capacity feature near 4.5~K remains nearly unchanged up to 30~kOe and does not exhibit the double-feature structure reported in Ref.~\cite{kumar2025induced}. The low-temperature magnetic heat capacity follows an approximately quadratic temperature dependence, consistent with reports on PrMgAl$_{11}$O$_{19}$ and PrZnAl$_{11}$O$_{19}$. Although such a power law is compatible with low-energy excitations in certain gapless quantum-disordered states, it does not uniquely establish a QSL ground state. The broad maximum is compatible with a low-energy CEF contribution, and its weak field dependence over the measured range does not by itself determine the underlying level scheme. We additionally explored a description using separate CEF contributions from two Pr environments, weighted according to their occupancies, following the approach adopted for NdZnAl$_{11}$O$_{19}$ \cite{cao2025magnetic}. However, the contributions could not be reliably resolved in our data, preventing a meaningful determination of the individual CEF splittings. Thus, our thermodynamic results do not establish a prominent field-dependent level splitting or a bulk induced-moment state.
	
	The dynamical measurements provide further insight into the low-temperature state. The zero-field $\mu$SR results are consistent with persistent fluctuations down to 0.27~K, without evidence for bulk static magnetism. The weak quasi-static local-field contribution observed in LF measurements may arise from muon-induced local distortions and hyperfine enhancement of the Pr nuclear moments, as discussed for other Pr-based compounds \cite{bu2022gapless,maclaughlin2009weak,foronda2015anisotropic}; however, an intrinsic slowly fluctuating contribution cannot be completely excluded. 

	We interpret the broad feature near 1.2~meV as a low-energy CEF excitation, close to the energy scale discussed in earlier INS studies of PrMgAl$_{11}$O$_{19}$ and PrZnAl$_{11}$O$_{19}$ [12,13]. Published point-charge calculations show that local Pr displacement can split the lowest non-Kramers doublet on the meV scale [15]. More generally, local symmetry-lowering perturbations can lift this degeneracy even when diffraction retains the average crystal symmetry. The observed framework disorder therefore motivates consideration of a distribution of local CEF splittings, although its magnitude is not established by the structural refinement. Random-strain splitting of non-Kramers doublets has been used to explain broad magnetic spectra in Pr$_2$Zr$_2$O$_7$~\cite{Martin2017DisorderQSI}.
	
	In this picture, an isolated low-energy quasi-doublet may consist of two singlets, with a singlet lowest state at each locally distorted Pr site. The broad ensemble response does not itself restore a doublet degeneracy or establish sufficient spectral weight at the much lower frequencies relevant to $\mu$SR. Singlet local ground states can nevertheless coexist with slow magnetic relaxation through hyperfine-enhanced nuclear dynamics and/or residual electronic fluctuations. The combination of split CEF singlets, broad magnetic spectral weight, and slow muon relaxation in Pr$_3$BWO$_9$ provides a relevant precedent~\cite{Nagl2024Pr3BWO9}, without determining the mechanism in the present compound. A locally split CEF manifold thus provides a plausible framework for the combined observations. The present measurements do not determine the low-energy tail of the splitting distribution or separate inhomogeneous broadening from lifetime effects. They also do not uniquely identify the origin of the muon relaxation or distinguish this framework from a disorder-affected induced quantum-Ising description.
	
	\section{Conclusion}	
	In summary, our combined structural, thermodynamic, magnetic, and spectroscopic investigations find no evidence for long-range magnetic order or spin freezing in PrMgAl$_{11}$O$_{19}$ down to the lowest measured temperatures. The neutron diffraction results are consistent with a hexagonal average structure described by a single crystallographic Pr site, with partial Al/Mg disorder at the framework site. The low-temperature magnetic heat capacity indicates low-energy excitations, the $\mu$SR spectra show persistent relaxation, and INS reveals a broad feature near 1.2~meV that we interpret as a low-energy CEF excitation. These observations are compatible with a locally split non-Kramers manifold in which singlet local ground states coexist with low-temperature magnetic relaxation through hyperfine effects and/or residual electronic fluctuations. The local splitting distribution and microscopic relaxation mechanism remain unresolved, and the measurements do not establish a specific QSL ground state. Our findings highlight the importance of considering both magnetic fluctuations and local crystal-field effects in understanding the low-temperature behavior of non-Kramers triangular magnets.
	
	\section*{Acknowledgment}	
	 We thank Yishui Zhou, Markos Skoulatos and Bastian Veltel for their assistance in the DC magnetization measurements in the Physics Lab. at the Heinz Maier-Leibnitz Zentrum (MLZ), Garching, and Dr.~O. Petracic for his assistance with the heat-capacity measurements performed using a PPMS and a dilution refrigerator system at Forschungszentrum Jülich. S.D. and D.G. acknowledge the postdoctoral funding from the European Union's Horizon 2020 research and innovation programme under the Marie Skłodowska-Curie grant agreement No 101034266. D.G. acknowledges the financial support from the Ministry of Education, Youth and Sports (MEYS) CR under the project OP JAK CZ.02.01.01/00/22$\_$008/0004591.
	
	\bibliography{Ref.bib}

@article{Nagl2024Pr3BWO9,
  author = {Nagl, J. and Flavi{\'a}n, D. and Hayashida, S. and
            Povarov, K. Yu. and Yan, M. and Murai, N. and
            Ohira-Kawamura, S. and Simutis, G. and Hicken, T. J. and
            Luetkens, H. and Baines, C. and Hauspurg, A. and
            Schwarze, B. V. and Husstedt, F. and Pomjakushin, V. and
            Fennell, T. and Yan, Z. and Gvasaliya, S. and Zheludev, A.},
  title = {Excitation spectrum and spin Hamiltonian of the frustrated
           quantum {Ising} magnet {${\mathrm{Pr}}_3{\mathrm{BWO}}_9$}},
  journal = {Physical Review Research},
  volume = {6},
  number = {2},
  pages = {023267},
  year = {2024},
  doi = {10.1103/PhysRevResearch.6.023267},
}

@article{Martin2017DisorderQSI,
  author = {Martin, N. and Bonville, P. and Lhotel, E. and
            Guitteny, S. and Wildes, A. and Decorse, C. and
            Ciomaga Hatnean, M. and Balakrishnan, G. and
            Mirebeau, I. and Petit, S.},
  title = {Disorder and Quantum Spin Ice},
  journal = {Physical Review X},
  volume = {7},
  number = {4},
  pages = {041028},
  year = {2017},
  doi = {10.1103/PhysRevX.7.041028},
}

@article{bu2022gapless,
	title={Gapless triangular-lattice spin-liquid candidate PrZnAl 11 O 19},
	author={Bu, Huanpeng and Ashtar, Malik and Shiroka, Toni and Walker, Helen C and Fu, Zhendong and Zhao, Jinkui and Gardner, Jason S and Chen, Gang and Tian, Zhaoming and Guo, Hanjie},
	journal={Physical Review B},
	volume={106},
	number={13},
	pages={134428},
	year={2022},
	publisher={APS}
}

@article{arnold2014mantid,
	title={Mantid—Data analysis and visualization package for neutron scattering and $\mu$ SR experiments},
	author={Arnold, Owen and Bilheux, Jean-Christophe and Borreguero, JM and Buts, Alex and Campbell, Stuart I and Chapon, L and Doucet, Mathieu and Draper, N and Leal, R Ferraz and Gigg, MA and others},
	journal={Nuclear instruments and methods in physics research section a: accelerators, spectrometers, detectors and associated equipment},
	volume={764},
	pages={156--166},
	year={2014},
	publisher={Elsevier}
}

@inproceedings{schweika2010xyz,
	title={XYZ-polarisation analysis of diffuse magnetic neutron scattering from single crystals},
	author={Schweika, Werner},
	booktitle={Journal of Physics: Conference Series},
	volume={211},
	number={1},
	pages={012026},
	year={2010}
}

@article{scharpf1993xyz,
	title={The XYZ-difference method with polarized neutrons and the separation of coherent, spin incoherent, and magnetic scattering cross sections in a multidetector},
	author={Sch{\"a}rpf, O and Capellmann, H},
	journal={Physica Status Solidi A (Applied Research);(Germany)},
	volume={135},
	number={2},
	year={1993}
}

@article{su2015dns,
	title={DNS: Diffuse scattering neutron time-of-flight spectrometer},
	author={Su, Yixi and Nemkovskiy, Kirill and Demirdi{\c{s}}, Sultan},
	journal={Journal of large-scale research facilities JLSRF},
	volume={1},
	pages={A27--A27},
	year={2015}
}

@article{ramirez2025short,
	title={Short-range order and hidden energy scale in geometrically frustrated magnets},
	author={Ramirez, Arthur P and Syzranov, SV},
	journal={Materials Advances},
	volume={6},
	number={4},
	pages={1213--1229},
	year={2025},
	publisher={The Royal Society of Chemistry}
}

@article{wen2019experimental,
	title={Experimental identification of quantum spin liquids},
	author={Wen, Jinsheng and Yu, Shun-Li and Li, Shiyan and Yu, Weiqiang and Li, Jian-Xin},
	journal={npj Quantum Materials},
	volume={4},
	number={1},
	pages={12},
	year={2019},
	publisher={Nature Publishing Group UK, London}
}

@article{fischer2000high,
	title={High-resolution powder diffractometer HRPT for thermal neutrons at SINQ},
	author={Fischer, P and Frey, G and Koch, M and K{\"o}nnecke, M and Pomjakushin, V and Schefer, J and Thut, R and Schlumpf, N and B{\"u}rge, R and Greuter, U and others},
	journal={Physica B: Condensed Matter},
	volume={276},
	pages={146--147},
	year={2000},
	publisher={Elsevier}
}

@article{cao2025magnetic,
	title={Magnetic ground state and persistent spin fluctuations in the triangular-lattice antiferromagnet NdZnAl 11 O 19},
	author={Cao, Yantao and Bu, Huanpeng and Shiroka, Toni and Walker, Helen C and Fu, Zhendong and Tian, Zhaoming and Zhao, Jinkui and Guo, Hanjie},
	journal={Physical Review B},
	volume={112},
	number={14},
	pages={144409},
	year={2025},
	publisher={APS}
}

@article{suter2012musrfit,
	title={Musrfit: a free platform-independent framework for $\mu$SR data analysis},
	author={Suter, A and Wojek, BM},
	journal={Physics Procedia},
	volume={30},
	pages={69--73},
	year={2012},
	publisher={Elsevier}
}

@article{maclaughlin2009weak,
	title={Weak quasistatic magnetism in the frustrated Kondo lattice Pr2Ir2O7},
	author={MacLaughlin, DE and Ohta, Y and Machida, Y and Nakatsuji, S and Luke, GM and Ishida, K and Heffner, RH and Shu, Lei and Bernal, OO},
	journal={Physica B: Condensed Matter},
	volume={404},
	number={5-7},
	pages={667--670},
	year={2009},
	publisher={Elsevier}
}

@article{li2020spin,
	title={Spin liquids in geometrically perfect triangular antiferromagnets},
	author={Li, Yuesheng and Gegenwart, Philipp and Tsirlin, Alexander A},
	journal={Journal of Physics: Condensed Matter},
	volume={32},
	number={22},
	pages={224004},
	year={2020},
	publisher={IOP Publishing}
}

@article{rodriguez1993recent,
	title={Recent advances in magnetic structure determination by neutron powder diffraction},
	author={Rodr{\'\i}guez-Carvajal, Juan},
	journal={Physica B: Condensed Matter},
	volume={192},
	number={1-2},
	pages={55--69},
	year={1993},
	publisher={Elsevier}
}

@article{khatua2023experimental,
	title={Experimental signatures of quantum and topological states in frustrated magnetism},
	author={Khatua, J and Sana, B and Zorko, A and Gomil{\v{s}}ek, M and Sethupathi, K and Rao, MS Ramachandra and Baenitz, M and Schmidt, B and Khuntia, P},
	journal={Physics Reports},
	volume={1041},
	pages={1--60},
	year={2023},
	publisher={Elsevier}
}

@article{zhao2026quenched,
	title={Quenched disorder in the triangular lattice antiferromagnet YbZn2GaO5},
	author={Zhao, Leshan and Chen, Tong and Stone, Matthew B and Zhang, Qiang and Sarkis, Colin L and Koohpayeh, SM and Broholm, Collin L},
	journal={Physical Review B},
	volume={113},
	number={1},
	pages={014437},
	year={2026},
	publisher={APS}
}

@article{foronda2015anisotropic,
	title={Anisotropic local modification of crystal field levels in Pr-based pyrochlores: a muon-induced effect modeled using density functional theory},
	author={Foronda, FR and Lang, F and M{\"o}ller, JS and Lancaster, T and Boothroyd, AT and Pratt, FL and Giblin, SR and Prabhakaran, D and Blundell, SJ},
	journal={Physical Review Letters},
	volume={114},
	number={1},
	pages={017602},
	year={2015},
	publisher={APS}
}

@article{li2024ising,
	title={Ising-type quantum spin liquid state in PrMgAl 11 O 19},
	author={Li, N and Rutherford, A and Wang, Y Y and Liang, H and Li, Q J and Zhang, Z J and Wang, H and Xie, W and Zhou, H D and Sun, X F},
	journal={Physical Review B},
	volume={110},
	number={13},
	pages={134401},
	year={2024},
	publisher={APS}
}

@article{tu2024gapped,
	title={Gapped quantum spin liquid in a triangular-lattice Ising-type antiferromagnet PrMgAl 11 O 19},
	author={Tu, CP and Ma, Zhen and Wang, HR and Jiao, YH and Dai, DZ and Li, SY},
	journal={Physical Review Research},
	volume={6},
	number={4},
	pages={043147},
	year={2024},
	publisher={APS}
}

@article{cao2024synthesis,
	title={Synthesis, disorder and Ising anisotropy in a new spin liquid candidate PrMgAl11O19},
	author={Cao, Yantao and Bu, Huanpeng and Fu, Zhendong and Zhao, Jinkui and Gardner, Jason S and Ouyang, Zhongwen and Tian, Zhaoming and Li, Zhiwei and Guo, Hanjie},
	journal={Materials Futures},
	volume={3},
	number={3},
	pages={035201},
	year={2024},
	publisher={IOP Publishing}
}

@article{kumar2025induced,
	title={Induced quantum magnetism on a triangular lattice of non-Kramers ions in PrMgAl11O19},
	author={Kumar, S and Klicpera, M and Eli{\'a}{\v{s}}, A and Kratochv{\'\i}lov{\'a}, M and Kancko, A and Correa, C and Za{\l}{{e}ski}, K and {\'S}liwi{\'n}ska-Bartkowiak, M and Colman, RH and Bastien, G},
	journal={Physical Review B},
	volume={111},
	number={17},
	pages={174444},
	year={2025},
	publisher={APS}
}

@article{ma2024possible,
	title={Possible gapless quantum spin liquid behavior in the triangular-lattice Ising antiferromagnet PrMgAl 11 O 19},
	author={Ma, Zhen and Zheng, Shuhan and Chen, Yingqi and Xu, Ruokai and Dong, Zhao-Yang and Wang, Jinghui and Du, Hong and Embs, Jan Peter and Li, Shuaiwei and Li, Yao and others},
	journal={Physical Review B},
	volume={109},
	number={16},
	pages={165143},
	year={2024},
	publisher={APS}
}

@article{gao2026spin,
	title={Spin excitation continuum from degenerate states in the mixed ferro-antiferromagnetic exchange system CeMgAl11O19},
	author={Gao, Bin and Chen, Tong and Liu, Chunxiao and Klemm, Mason L and Zhang, Shu and Ma, Zhen and Xu, Xianghan and Won, Choongjae and McCandless, Gregory T and Rao, Karthik and others},
	journal={Science Advances},
	volume={12},
	number={10},
	pages={eaed7778},
	year={2026},
	publisher={American Association for the Advancement of Science}
}

@article{gagarin2024heat,
	title={Heat Capacity and Magnetic Properties of PrMgAl11O19},
	author={Gagarin, PG and Gus’ kov, AV and Gus’ kov, VN and Khoroshilov, AV and Efimov, NN and Gavrichev, KS},
	journal={Russian Journal of Inorganic Chemistry},
	volume={69},
	number={10},
	pages={1532--1539},
	year={2024},
	publisher={Springer}
}

@article{ashtar2019reznal,
	title={REZnAl 11 O 19 (RE= Pr, Nd, Sm--Tb): a new family of ideal 2D triangular lattice frustrated magnets},
	author={Ashtar, M and Marwat, MA and Gao, YX and Zhang, ZT and Pi, L and Yuan, SL and Tian, ZM},
	journal={Journal of Materials Chemistry C},
	volume={7},
	number={32},
	pages={10073--10081},
	year={2019},
	publisher={Royal Society of Chemistry}
}

@article{kumar2026crystal,
	title={Crystal-field-driven magnetoelectric coupling in the non-Kramers hexaaluminate PrMgAl₁₁O₁₉},
	author={Kumar, Sonu and Bastien, Ga{\"e}l and Colman, Ross H and Savinov, Maxim and Proschek, Petr and Vali{\v{s}}ka, Michal and Kempi{\'n}ski, Mateusz and Kempi{\'n}ski, Wojciech and {\'S}liwi{\'n}ska-Bartkowiak, Ma{\l}gorzata and Kamba, Stanislav},
	journal={Journal of Alloys and Compounds},
	volume={1061},
	pages={187535},
	year={2026},
	publisher={Elsevier}
}

@article{zhu2017disorder,
	title={Disorder-induced mimicry of a spin liquid in YbMgGaO 4},
	author={Zhu, Zhenyue and Maksimov, PA and White, Steven R and Chernyshev, AL},
	journal={Physical Review Letters},
	volume={119},
	number={15},
	pages={157201},
	year={2017},
	publisher={APS}
}

@article{freedman2010site,
	title={Site specific X-ray anomalous dispersion of the geometrically frustrated kagom{\'e} magnet, herbertsmithite, ZnCu3 (OH) 6Cl2},
	author={Freedman, Danna E and Han, Tianheng H and Prodi, Andrea and Muller, Peter and Huang, Qing-Zhen and Chen, Yu-Sheng and Webb, Samuel M and Lee, Young S and McQueen, Tyrel M and Nocera, Daniel G},
	journal={Journal of the American Chemical Society},
	volume={132},
	number={45},
	pages={16185--16190},
	year={2010},
	publisher={ACS Publications}
}

@article{janssen2017magnetization,
	title={Magnetization processes of zigzag states on the honeycomb lattice: Identifying spin models for $\alpha$-RuCl 3 and Na 2 IrO 3},
	author={Janssen, Lukas and Andrade, Eric C and Vojta, Matthias},
	journal={Physical Review B},
	volume={96},
	number={6},
	pages={064430},
	year={2017},
	publisher={APS}
}

@article{do2017majorana,
	title={Majorana fermions in the Kitaev quantum spin system $\alpha$-RuCl3},
	author={Do, Seung-Hwan and Park, Sang-Youn and Yoshitake, Junki and Nasu, Joji and Motome, Yukitoshi and Kwon, Yong Seung and Adroja, DT and Voneshen, DJ and Kim, Kyoo and Jang, T-H and others},
	journal={Nature Physics},
	volume={13},
	number={11},
	pages={1079--1084},
	year={2017},
	publisher={Nature Publishing Group UK London}
}

@article{turner1985skewed,
	title={Skewed-field technique in muon-spin rotation: Kubo-Toyabe longitudinal and transverse relaxation functions},
	author={Turner, Ralph Eric},
	journal={Physical Review B},
	volume={31},
	number={1},
	pages={112},
	year={1985},
	publisher={APS}
}

@article{ding2019gapless,
	title={Gapless spin-liquid state in the structurally disorder-free triangular antiferromagnet NaYbO 2},
	author={Ding, Lei and Manuel, Pascal and Bachus, Sebastian and Gru{\ss}ler, Franziska and Gegenwart, Philipp and Singleton, John and Johnson, Roger D and Walker, Helen C and Adroja, Devashibhai T and Hillier, Adrian D and others},
	journal={Physical Review B},
	volume={100},
	number={14},
	pages={144432},
	year={2019},
	publisher={APS}
}

@article{khatua2026spin,
	title={Spin-liquid-like spin dynamics in the frustrated antiferromagnet TbBO 3},
	author={Khatua, J and Tay, D and Shiroka, T and Pregelj, M and Kargeti, K and Panda, SK and Stenning, GBG and Manuel, P and Le, MD and Adroja, DT and others},
	journal={Physical Review B},
	volume={113},
	number={17},
	pages={174406},
	year={2026},
	publisher={APS}
}

@article{paddison2017continuous,
	title={Continuous excitations of the triangular-lattice quantum spin liquid YbMgGaO4},
	author={Paddison, Joseph AM and Daum, Marcus and Dun, Zhiling and Ehlers, Georg and Liu, Yaohua and Stone, Matthew B and Zhou, Haidong and Mourigal, Martin},
	journal={Nature Physics},
	volume={13},
	number={2},
	pages={117--122},
	year={2017},
	publisher={Nature Publishing Group UK London}
}
\end{document}